\documentclass[%
aip,
apl,
floatfix,
 amsmath,amssymb,
 reprint,%
]{revtex4-1}

\usepackage{graphicx}
\usepackage{dcolumn}
\usepackage{bm}

\usepackage[utf8]{inputenc}
\usepackage[T1]{fontenc}
\usepackage{placeins}
\usepackage{mathptmx}
\usepackage{etoolbox}
\usepackage{siunitx}
\usepackage{placeins}

\makeatletter
\def\@email#1#2{%
 \endgroup
 \patchcmd{\titleblock@produce}
  {\frontmatter@RRAPformat}
  {\frontmatter@RRAPformat{\produce@RRAP{*#1\href{mailto:#2}{#2}}}\frontmatter@RRAPformat}
  {}{}
}%
\makeatother
\begin{document}

\preprint{AIP/123-QED}

\title{Tunable dispersion engineering in thin active region mid-IR QCL combs}

\author{Zheheng Xu}
 \affiliation{Department of Electrical and Computer Engineering, The University of Texas at Austin, Austin, TX 78712, USA}
 \email{zhehengxu@utexas.edu}

\author{Dominik Burghart Alvarez}%
\affiliation{Walter Schottky Institute, Technical University of Munich, Am Coulombwall 4, Garching, 85748, Germany}%

\author{Mithun Roy}
\affiliation{Department of Electrical and Computer Engineering, The University of Texas at Austin, Austin, TX 78712, USA}%

\author{Rongxing Tang}
\affiliation{Department of Electrical and Computer Engineering, The University of Texas at Austin, Austin, TX 78712, USA}%

\author{Sadhvikas Addamane}
\affiliation{Sandia National Laboratories, Albuquerque, NM 87123, USA}%

\author{Gerhard Boehm}
\affiliation{Walter Schottky Institute, Technical University of Munich, Am Coulombwall 4, Garching, 85748, Germany}%

\author{Mikhail A. Belkin}
\affiliation{Walter Schottky Institute, Technical University of Munich, Am Coulombwall 4, Garching, 85748, Germany}%

\author{David Burghoff}
\affiliation{Department of Electrical and Computer Engineering, The University of Texas at Austin, Austin, TX 78712, USA}%

\date{\today}

\begin{abstract}
Quantum cascade laser (QCL) frequency combs are promising ultra-compact, broadband mid-infrared light sources for applications in spectroscopy, sensing, and optical communications. Reducing the thickness of the QCL active region improves heat extraction, allowing for higher continuous-wave operating temperatures and better compatibility with photonic integration. Unfortunately, thinning the active region also increases the waveguide dispersion of the cavity so that conventional Fabry–Pérot devices usually end up lasing in a single mode rather than forming a broadband comb. Although on-chip dispersion engineering of QCLs with thin active regions can work, the resulting dispersion may still differ from what is exactly needed for comb operation, as fabrication-induced deviations may further increase the mismatch between the designed and actual dispersion, particularly in QCLs with thin active regions. As a result, it has been difficult to achieve efficient heat dissipation and comb-friendly dispersion at the same time. Here, we show that a Gires–Tournois interferometer (GTI) can be used to compensate the dispersion of a Fabry–Pérot QCL whose active region is only \SI{500}{\nm} thick. A gold mirror placed near the rear facet forms a tunable GTI, and by adjusting its position we can cancel enough of the cavity's dispersion to recover broadband comb operation---something the bare device could not achieve at any bias. The result shows a compact mid-infrared comb that can adjust dispersion after fabrication, which does not require additional regrowth or recoating.
\end{abstract}

\maketitle

\section{\label{sec:level1}Introduction}

QCL frequency combs\cite{faist1994quantum,burghoff2014terahertz} have emerged as promising ultra-compact broadband sources in the mid-infrared spectral region\cite{hugi2012mid}. Unlike conventional frequency comb technologies, comb formation in QCLs originates from intrinsic four-wave mixing enabled by the large intersubband optical nonlinearity of the active region\cite{consolino2019fully}. QCL combs have attracted much attention for spectroscopy\cite{villares2014dual}, sensing\cite{benirschke2021frequency}, and optical communications\cite{hu2021chip,corrias2022analog} due to their advantages such as compactness, broadband operation, and powerful output. However, if mid-infrared combs are designed to leave the lab for commercial use---one can imagine them on portable platforms or even space-based sensing systems---their thermal management and operating temperature will need to improve as required by harsh environments. The most straightforward fabrication method that one usually thinks of to reduce thermal resistance of a QCL is simply to make the active region thinner if the waveguide design and doping are adapted accordingly\cite{figueiredo2017progress,monastyrskyi2013impact}. Some advanced thermal management methods, such as episide down mounting and buried heterostructure regrowth, are helpful, but they often lead to greater complexity and higher cost\cite{tsekoun2006improved,spagnolo2008improved,beck2000buried}. In contrast, a thinner active region can address the problem from the source by reducing the thermal resistance right where heat is produced\cite{monastyrskyi2013impact}. Devices designed in this way have already proven better heat dissipation, operating at lower biases and higher continuous-wave temperatures while still providing high-power emission\cite{curwen2021thin} and are compatible with large-scale photonic integration\cite{liang2021recent}.

Despite these advantages, the realization of broadband and stable frequency-comb operation in thin-active-region QCLs remains challenging. Efficient comb formation relies on phase matching among the longitudinal modes of the cavity, which is governed by the group-velocity dispersion (GVD)---the combined contribution of the material, the waveguide, and the gain. As the active region gets thinner, the core confinement factor becomes weaker\cite{sirtori1998long} and the mode extends into the surrounding cladding layers. The waveguide geometry therefore plays an important role in determining the effective index and the total GVD of the cavity\cite{may2021supercontinuum,wang2020mid}. Although one can design waveguide layers to control the dispersion, it depends not only on the waveguide design, but also on how closely the fabricated structure matches that design to achieve the precise dispersion required for stable comb operation. In devices with ultra-thin active regions, even small changes in waveguide ridge width or layer thicknesses may cause large differences from the target GVD. As a result, thin active region QCLs may still prefer single-mode operation in Fabry-Pérot cavities---achieving the dispersion control needed for stable frequency comb generation remains a significant challenge.

Several dispersion-engineering techniques have been developed to compensate the intrinsic dispersion of QCLs, including chirped-corrugation waveguides\cite{burghoff2014terahertz} and dielectric GTI coatings\cite{lu2017dispersion,lu2018shortwave}. Though these approaches provide effective dispersion control, some of them suffer from absorption losses that increase threshold current density of the device, which partially undo its thermal benefits as a result of higher operating temperature\cite{bidaux2017plasmon}. In addition, fabrication imperfections may cause larger mismatch from the target GVD in QCLs with ultra-thin active regions, narrowing the tolerance window for achieving comb operation and increasing the need for precise dispersion compensation\cite{yang2017achieving}. Although improved process control and repeated adjustments to  the design and fabrication can reduce this mismatch, an increase in cost and complexity becomes inevitable with these approaches. For each new design, several rounds of fabrication that extends the development time may also be required. Under these conditions, tunability becomes especially attractive: it provides an extra degree of freedom that can be used to keep the device inside its limited comb-operating window in a more efficient way.

However, most dispersion engineering is done at the fabrication stage: once the waveguide has been etched or the coating deposited, the dispersion profile is fixed, and there is no way to adjust it if the device falls outside its comb window. Tuning after fabrication has been attempted with integrated thermal heaters\cite{liu2025near,ji2025dispersive}, but a heater is, after all, just another heat source---hardly appealing in a device whose chief virtue is thermal, and a likely impediment to continuous-wave comb operation. What is needed is a form of dispersion compensation that is tunable but adds no heat.

In this work, we extend the concept of tunable GTI dispersion compensation\cite{hillbrand2018tunable} to the highly dispersion-sensitive regime of ultra-thin active-region QCLs by incorporating a gold GTI mirror into a Fabry–Pérot cavity featuring a \SI{500}{\nm}-thick active region. Like a chirped mirror, a GTI introduces different reflection delays for different optical frequencies to form extra dispersion; in this case, these delays arise from interference between multiple reflections in the short cavity formed by the laser facet and the gold mirror and can be tuned by adjusting their separation distance. The GTI mirror, positioned close to the rear facet of the laser cavity, therefore provides tunable dispersion compensation that enables stable frequency-comb operation by mitigating dispersion-related limitations\cite{villares2016dispersion}. The mirror does not touch the laser, so it does not directly affect anything in the cavity and adds no heat, and the thermal advantages of the thin active region are maintained. The photonic penalty of the thin core is circumvented while its benefits are kept, which is precisely what compact sensing applications require.

\section{Design and setup}

\begin{figure}[htp]
\includegraphics{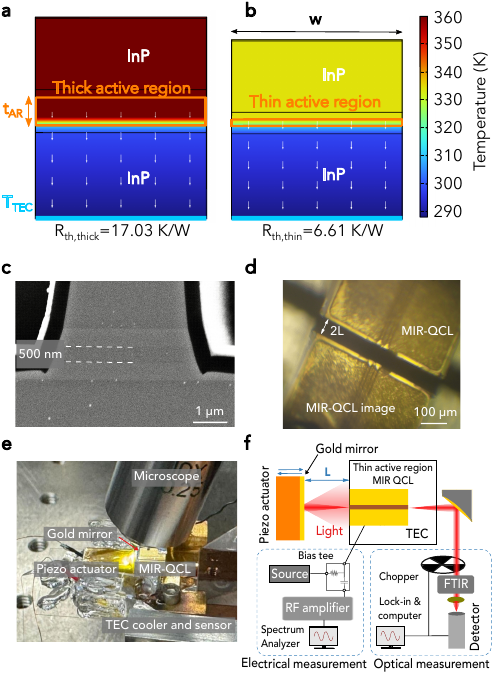}
\caption{\label{Fig1_SEM_setup}
Simplified thermal simulations of QCL cross sections comparing (a) a thick active region ($t_{\mathrm{AR}}=\SI{2}{\um}$) and (b) a thin active region ($t_{\mathrm{AR}}=\SI{0.5}{\um}$). The temperature distribution is shown by the color map, and the white arrows denote the heat-flow direction. All simulation conditions, including the dissipated power and device geometry, are kept identical except for the active-region thickness.
(c) Scanning electron microscopy image of the QCL facet used in this work.
(d) Optical microscope image of the QCL facet and the adjacent gold GTI mirror. The facet-to-mirror separation corresponds to an effective cavity length of $L=\SI{34}{\um}$.
(e) Photograph of the GTI-integrated mid-infrared QCL mounted on a thermoelectric cooling platform for continuous-wave operation and dispersion-controlled characterization.
(f) Schematic illustration of the thin active QCL coupled to a mechanically tunable GTI cavity, together with the experimental configuration employed for optical and RF spectroscopy measurements.
}
\end{figure}

The mid-infrared QCLs investigated in this work used a 9-stage QCL active region designed for operation at around \SI{6.2}{\um}. Details of the active region layers thickness are given in Ref.~[\onlinecite{burghart2025multi}]. The devices were grown on an InP substrate n-doped to \SI{3}{}-\SI{5e18}{cm^{-3}}. The growth started with a \SI{100}{\nm} etch-stop layer of $\textup{In}_{0.53}\textup{Ga}_{0.47}\textup{As}$ n-doped to \SI{2.5e18}{cm^{-3}}, followed by a \SI{4}{\um}-thick lower cladding layer of InP n-doped to \SI{1.5e16}{cm^{-3}}, a \SI{500}{\nm}-thick seperate lower waveguide confinement layer of $\textup{In}_{0.53}\textup{Ga}_{0.47}\textup{As}$ n-doped to \SI{2e16}{cm^{-3}}, a 9-stage QCL active region, a \SI{500}{\nm}-thick seperate upper waveguide confinement layer of $\textup{In}_{0.53}\textup{Ga}_{0.47}\textup{As}$ n-doped to \SI{2e16}{cm^{-3}}, a \SI{4.5}{\um}-thick upper cladding layer of InP n-doped to \SI{1.5e16}{cm^{-3}}, and finally a \SI{500}{\nm}-thick plasmon confinement layer made of InP n-doped to \SI{5e18}{cm^{-3}}. The devices were dry-etching-based fabricated into ridge waveguide Fabry–Pérot lasers using standard dry-etching-based QCL processing techniques and mounted on AlN submounts in a conventional epi-up (substrate-side-down) configuration. The thin active-region design reduces thermal resistance, so the device can operated in practical continuous-wave mode while keeping the conventional mounting scheme, which simplifies device packaging. A scanning electron microscope image of the laser facet is shown in Fig.~\ref{Fig1_SEM_setup}(c), where the ultra-thin active region is clearly visible. At this thickness, the active region is comparable to that of a conventional near-infrared interband laser, yet it retains the properties that make intersubband devices good comb sources---strong optical nonlinearity and ultrafast carrier dynamics.

The chief reason to use such a thin active region is thermal. To illustrate this, Figs.~\ref{Fig1_SEM_setup}(a) and \ref{Fig1_SEM_setup}(b) show simplified two-dimensional layer-stack thermal simulations comparing the \SI{500}{\nm}-thick design with a conventional \SI{2}{\um}-thickness QCL. The temperature distribution and heat-flow were calculated using a finite-element method implemented in COMSOL Multiphysics. The out-of-plane thermal conductivity was assumed to be a moderate value of $\kappa_\perp=\SI{1.2}{\W}/(\SI{}{\m}\cdot\SI{}{\K})$\cite{villalobos2022correlation}, while both devices were simulated under identical operating conditions using a conventional QCL bias voltage of \SI{7}{\V} and a drive current of \SI{1}{\A}. The ridge width was fixed at $w=\SI{12}{\um}$, and the simulated structure, starting from the bottom, consisted of a \SI{6}{\um}-thick lower InP layers, \SI{500}{\nm} lower InGaAs waveguide confinement layer,  the active region, \SI{500}{\nm} upper InGaAs waveguide confinement layer, \SI{5}{\um} upper InP layers, and \SI{100}{\nm}-thick Au layer representing the top metalization, respectively. The Au layer was included to account for heat spreading through the top metallization. The bottom surface of the lower InP layer was maintained at $T_{\mathrm{TEC}}=\SI{288}{\K}$ to simulate thermoelectric cooling, and heat dissipation through the sidewalls was neglected. With everything else held fixed, the thin-active-region device stays cooler, and its temperature profile is far more uniform; the conventional structure, by contrast, develops a hot spot at its center along with strong thermal gradients. Consistent with these temperature distributions, the corresponding effective thermal resistances of thick and thin active region are $R_{\mathrm{th,thick}}=\SI{17.03}{\K/\W}$ and $R_{\mathrm{th,thin}}=\SI{6.61}{\K/\W}$, representing an approximately $61\%$ thermal resistance reduction in the thin-active-region device. If anything this simulation understates the case, since a real thin-active-region device is also driven at much lower voltage and current than its conventional counterpart.

Despite these thermal advantages, optical confinement factor decreases as the active-region thickness is reduced, which results in greater modal overlap with the surrounding waveguide structure. Consequently, the contribution of waveguide layers to the total cavity GVD is expected to play a more significant role\cite{wang2020mid}, especially when thicker waveguide layers are used to modified the GVD of QCLs with thin active region. Fabrication variation in these layers may cause higher residual dispersion mismatch, requiring additional dispersion engineering to support stable frequency-comb operation. To address this challenge, a tunable GTI was implemented by positioning a gold mirror near the rear facet of the laser cavity. A microscope image of the device and GTI mirror is shown in Fig.~\ref{Fig1_SEM_setup}(d). The image contains both the physical device and its reflection, separated by a distance approximately equal to twice the mirror–facet spacing $L$. The sub-\SI{100}{\um} air gap enables efficient optical feedback while preserving electrical and thermal isolation.
The GTI mirror was mounted on a piezoelectric actuator and could be continuously positioned between approximately \SI{5}{\um} and \SI{100}{\um} from the uncoated laser facet by applying a separate voltage between \SI{0}{\V} and \SI{100}{\V}. This wide tuning range allows the GTI-induced dispersion to be controlled precisely---enough to compensate the large intrinsic dispersion of the thin-active-region cavity. As a result, stable comb operation can be accessed simply by choosing the right mirror positions.
An overview of the experimental platform is shown in Fig.~\ref{Fig1_SEM_setup}(e). The QCL was thermoelectrically cooled and operated at \SI{288}{\K}. The gold retroreflector was directly attached to a piezoelectric actuator and positioned adjacent to the rear laser facet without the use of focusing optics\cite{hillbrand2018tunable,burghoff2019microelectromechanical}, while the light emitted from the front facet was collected for further characterization. The actuator was bonded directly to the QCL submount using optical adhesive, providing mechanical stability and ensuring that environmental fluctuations are common mode, and the complete GTI-integrated laser assembly occupied a footprint of less than \SI{2}{\cm}. Furthermore, lateral, transverse, and angular alignment tolerances were found to be non-critical, greatly simplifying device assembly compared with conventional external-cavity configurations. As a result, the GTI-integrated device can be implemented using a rapid, compact, and reliable packaging approach while maintaining efficient optical feedback.
As illustrated in Fig.~\ref{Fig1_SEM_setup}(f), optical and radio-frequency properties were characterized as a function of mirror position. Optical spectra were acquired using an FTIR spectrometer under continuous-wave operation with mechanical chopping, while radio-frequency beatnote signals were extracted through a bias-tee, amplified by a low-noise amplifier, and analyzed using a spectrum analyzer.

\begin{figure}[!htp]
\includegraphics{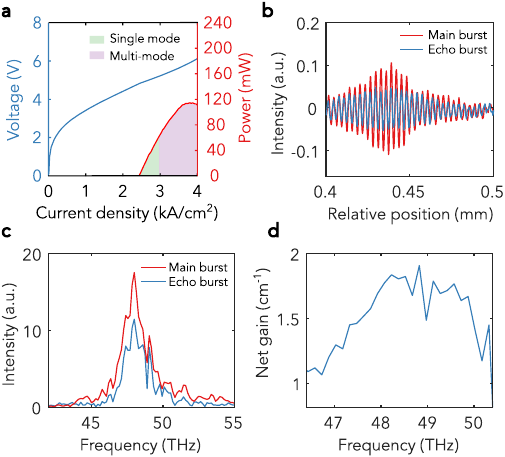}
\caption{\label{fig2_IVL_FT_gain}
(a) Current–voltage–light output characterization of the thin-active-region QCL without gold GTI mirror. The shaded area under the current–light plot denotes the operating regimes of the QCL.
(b) Dispersion measurement using the Fourier transform method under subthreshold condition. The main (zeroth) burst and echo (first-order) burst from the Fourier-transform infrared spectrometer are temporally aligned for comparison.
(c) Fourier-transformed spectra corresponding to the individually windowed and temporally aligned zeroth-order and first-order interferometric bursts, showing the spectral envelopes of the selected burst orders rather than the mode-resolved emission spectrum.
(d) Reconstructed average gain spectra of the QCL under subthreshold condition, obtained via Fourier transform method.
}
\end{figure}

\section{Results}
Before introducing any dispersion compensation, we first characterized the bare QCL under continuous-wave operation; the current–voltage–light characteristics are shown in Fig.~\ref{fig2_IVL_FT_gain}(a). Conventional mid-infrared QCLs typically require voltages approaching \SI{10}{\V} and current densities exceeding $\SI{2}[] \; \SI{}{\kA}/\SI{}{\cm}^2$---volumetric power densities on the order of $\SI{2e5}{} \; \SI{}{\kW}/\SI{}{\cm}^3$.\cite{zhu2006analysis} The thin-active-region device measured here operates at substantially lower voltage and current, consuming less electrical power and generating less heat. Despite these advantages, the emission characteristics of the bare device reveal the limitations associated with the increased dispersion of the thin-core waveguide. As shown in Fig.~\ref{fig2_IVL_FT_gain}(a), only single-mode and incoherent multi-mode operation are observed, with no evidence of stable frequency-comb formation.
To quantify the underlying dispersion, we used the Fourier Hakki-Paoli method\cite{hakki1975gain,hofstetter2002measurement}. When the laser is biased below threshold, its interferogram contains multiple bursts---one for each successive reflection within the Fabry–Pérot cavity. By individually windowing and temporally aligning the different burst orders [Fig.~\ref{fig2_IVL_FT_gain}(b)]\cite{liu2025near,guo2003measurement} and Fourier transforming them, one can extract the amplitude and phase of the main and echo bursts [Fig.~\ref{fig2_IVL_FT_gain}(c)], and comparing the two yields the subthreshold modal gain and the GVD simultaneously. The average gain spectrum of the bare QCL measured this way is shown in Fig.~\ref{fig2_IVL_FT_gain}(d)\cite{kruck2000improved}. Note that the gain obtained from their amplitude ratio and the dispersion obtained from their spectral phase are not significantly affected by the finite spectral resolution when the window function is appropriately chosen. The absence of individual modes in the displayed burst-transform magnitudes therefore does not indicate a limitation of the extraction\cite{hofstetter2002measurement}.

\begin{figure}[!htp]
\includegraphics{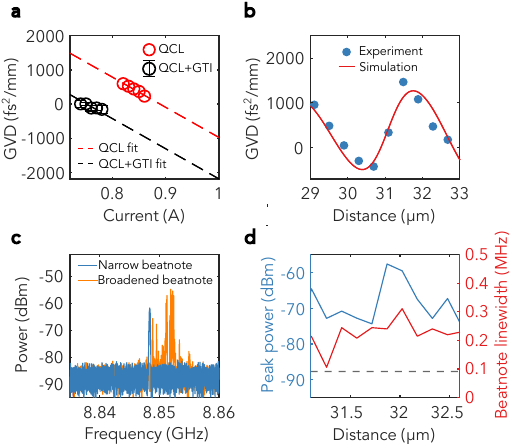}
\caption{\label{fig3_dispersion_beatnote}
(a) Group velocity dispersion of the QCL with and without GTI-based dispersion compensation, measured at multiple subthreshold bias points. During the measurement, the GTI mirror was positioned \SI{30.5}{\um} from the QCL facet. Dashed lines represent linear fits illustrating the dispersion evolution as a function of bias.
(b) Measured and simulated GVD of the GTI-integrated QCL at mirror distances spanning one GTI tuning cycle, at a fixed subthreshold bias of \SI{0.8}{\A}. 
(c) Beatnotes measured at GTI mirror distances of \SI{31.8}{\um} and \SI{28.2}{\um}. Narrow beatnotes correspond to coherent comb operation, while broadened beatnotes indicate incoherent or unstable multimode states.
(d) Beatnote linewidth and peak power as a function of GTI cavity distance within a single oscillation period for the `on-resonance' regime. The black dashed line indicates the RF power noise level.
}
\end{figure}

We measured the dispersion of both the bare QCL and the same device with the tunable GTI; Fig.~\ref{fig3_dispersion_beatnote}(a) compares the extracted GVD in the two cases. For the initial characterization the GTI was not yet permanently fixed to the same heatsink using optical glue, which let us adjust the mirror position flexibly and compare a wide range of cavity lengths in a repeatable way. Unfortunately, in this arrangement small vibrations and alignment drifts between the QCL and the external mirror introduced fluctuations into the extracted GVD, so multiple measurements were acquired and averaged at each mirror position, producing a consistent dispersion trend. The GTI mirror was then bonded directly to the QCL assembly, suppressing the relative cavity fluctuations for the measurements that followed. Since the GTI-induced dispersion is set primarily by the mirror reflectivity and the cavity length, bonding should preserve the dispersion response while improving its stability, and we therefore use the averaged free-space measurements to represent the GTI-induced dispersion here. The extracted GVD depends approximately linearly on subthreshold bias current, allowing us to extrapolate to the operating bias where combs actually form. Because the GTI's contribution is dominated by the external cavity geometry and should be largely independent of bias, the GTI-integrated data were fitted using the same current-dependent slope\cite{burghoff2016dispersion}. The difference between the two datasets is the net anomalous dispersion introduced by the GTI---direct confirmation that it acts as a tunable dispersion compensator. Fig.~\ref{fig3_dispersion_beatnote}(b) compares the measured and simulated GTI-induced GVD over one tuning period, where distance is extracted from the microscope and simulation is based on analytical GTI reflection-phase model\cite{diels2006ultrashort}; the tunability is broad enough to compensate the large intrinsic dispersion of the thin-active-region cavity.

\begin{figure*}[!tbp]
\includegraphics{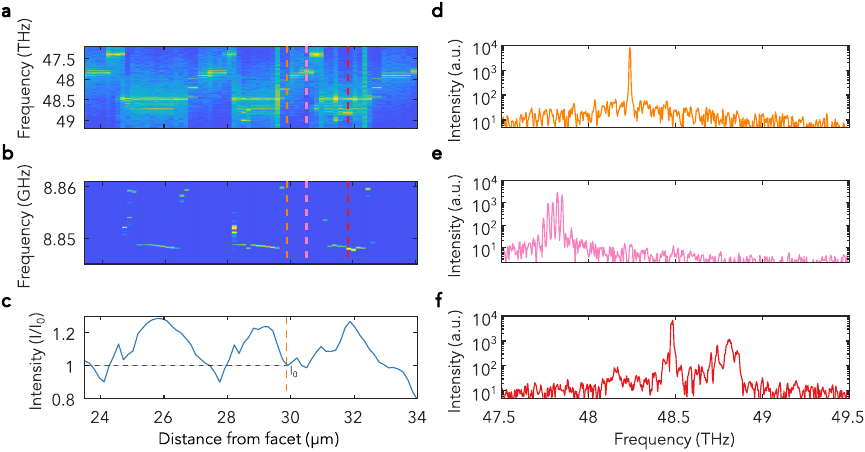}
\caption{\label{fig4_map_spectrum}
(a) Spectral map showing the evolution of the QCL emission spectrum as a function of GTI mirror displacement. The dashed lines indicate the mirror positions corresponding to the representative spectra presented in panels (d)-(f).
(b) Beatnote map corresponding to the mirror displacement, highlighting regions of periodic frequency comb formation.
(c) Optical intensity map of the GTI-integrated QCL as a function of GTI cavity length. The measured optical intensity is normalized to $I_{0}$, corresponding to the output intensity of the QCL operating in the single-mode regime.
(d) Single-mode continuous-wave optical spectrum measured at an off-resonance GTI condition, shown for comparison.
(e) Optical spectrum of a higher-order multimode or comb state under an `off-resonance' GTI condition.
(f) Corresponding optical comb spectrum at the GTI `on-resonance' position.
All measurements were performed under continuous-wave operation at a fixed bias current of \SI{1.1}{\A}.
}
\end{figure*}

The impact of this dispersion compensation on frequency-comb formation is also confirmed by radio-frequency beatnote measurements. As shown in Fig.~\ref{fig3_dispersion_beatnote}(c), when the GTI mirror is positioned near an optimal cavity length, a narrow and stable beatnote appears at a bias current of \SI{1.1}{\A}. Under identical conditions, the same QCL without the GTI never produced a comparable beatnote---not even when coupled to a position tunable silicon reflector with less reflectivity and insufficient compensation---demonstrating that it is the GTI's dispersion compensation that enables comb operation. At non-optimal mirror positions, broadened and multi-peaked beatnotes are observed, indicating incomplete phase locking and residual dispersion. The evolution of the beatnote within a single GTI tuning period is shown in Fig.~\ref{fig3_dispersion_beatnote}(d). Narrow beatnotes appear only over a limited range of mirror positions---the GTI `on-resonance' condition, where the dispersion compensation is effective. There, the beatnote reaches a signal-to-noise ratio of roughly \SI{30}{\dB} and a linewidth as low as approximately \SI{100}{\kHz}.

The influence of the tunable GTI on the optical and radio-frequency characteristics of the QCL was further investigated. Figs.~\ref{fig4_map_spectrum}(a-c) show the evolution of the optical spectrum, radio-frequency beatnote, and normalized optical intensity, respectively, as a function of GTI mirror position under continuous-wave operation at a fixed bias current of \SI{1.1}{\A}. Periodic modulation of all three quantities is observed, consistent with the phase-sensitive interference mechanism of the GTI structure\cite{gires1964interferometer,han2014broadband}. The observed modulation period of approximately \SI{3}{\um} is roughly $\lambda/2$ at the \SI{6.12}{\um} emission wavelength, as expected for a GTI---the optical phase repeats every half wavelength of mirror displacement\cite{zeng2017long}. Physically, the GTI's reflectivity and dispersion both oscillate with mirror position, periodically modulating the conditions needed for comb formation.
Each tuning cycle contains a distinct `on-resonance' region (the red dashed line in the evolution maps) where broadband optical emission coincides with a narrow electrical beatnote---the signature of comb operation. A representative spectrum from this regime, with a bandwidth approaching \SI{1}{\THz}, is shown in Fig.~\ref{fig4_map_spectrum}(f). In other words, effective compensation occurs only when the GTI resonance is properly aligned with the QCL emission spectrum, bringing the overall cavity dispersion close to zero\cite{mezzapesa2019tunable}. `Off-resonance' mirror positions do not compensate enough, and the device reverts to single-mode operation with no detectable beatnote; a representative single-mode spectrum from this regime is shown in Fig.~\ref{fig4_map_spectrum}(d) and marked by the orange dashed lines in the evolution maps.
Interestingly, the normalized optical intensity exceeds unity within the comb-operating region---the front-facet output power is up to roughly $30\%$ higher than that of the reference single-mode state. We attribute this enhancement to GTI-induced changes in the effective cavity reflectivity and mirror loss, which alter the laser threshold, the intracavity field distribution, and the optical extraction efficiency. At other mirror positions---the pink dashed lines in the evolution maps, shown in Fig.~\ref{fig4_map_spectrum}(e)---higher-order spectral structures appear, possibly indicating the emergence of harmonic or higher-order comb states\cite{forrer2021self,mansuripur2016single,ozawa2008high}. Also evident in the spectrum map is a clear shift in the center frequency of the output, which occurs as a result of the GTI's constructive interference condition preferring different portions of the gain spectrum.

\section{Conclusion}
In conclusion, we have demonstrated continuous-wave frequency comb generation from a mid-infrared quantum cascade laser featuring an ultra-thin \SI{500}{\nm}-thick active region through the integration of a gold GTI mirror. The GTI's tunable dispersion compensation counteracts the enhanced waveguide dispersion and cavity sensitivity of the thin active region, allowing stable combs to form with bandwidths approaching \SI{1}{\THz}. As the GTI cavity is tuned, the device transitions reproducibly between single-mode and comb regimes, with narrow radio-frequency beatnotes marking coherent comb operation. By pairing the thermal and efficiency advantages of an ultrathin active region with external dispersion engineering, we obtain a simple and practical route to compact, continuous-wave mid-infrared combs operating at high temperature---and, we expect, a useful platform for developing broadband, energy-efficient QCL combs for spectroscopy, sensing, and integrated photonics.

\begin{acknowledgments}
This material is based upon work supported by the National Science Foundation under Grant No. 2046772, AFOSR MURI FA9550-24-1-0349, and DARPA grant D25AC00351-00; this research is funded in part by the Gordon and Betty Moore Foundation through Grant GBMF11446 to
the University of Texas at Austin to support the work of D.B. This work was performed, in part, at the Center for Integrated Nanotechnologies, an Office of Science User Facility operated for the US Department of Energy (DOE) Office of Science. Sandia National Laboratories is a multimission laboratory managed and operated by National Technology \& Engineering Solutions of Sandia, LLC, a wholly-owned subsidiary of Honeywell International, Inc., for the US DOE’s National Nuclear Security Administration under contract DE-NA-0003525. The views expressed in the article do not necessarily represent the views of the US DOE or the United States Government.
\end{acknowledgments}

\section*{AUTHOR DECLARATIONS}
\subsection*{Conflict of Interest}
The authors have no conflicts to disclose.
\subsection*{Author Contributions}
\textbf{Zheheng Xu}: Formal analysis (lead); Investigation (lead); Methodology (equal); Software (equal); Writing – original draft (lead); Writing – review \& editing (equal). \textbf{Dominik Burghart}: Methodology (equal); Validation (equal); Resources (equal). \textbf{Mithun Roy}: Methodology (equal); Investigation (supporting). \textbf{Rongxing Tang}: Validation (equal). \textbf{Sadhvikas Addamane}: Resources (equal). \textbf{Gerhard Boehm}: Methodology (equal); Resources (equal). \textbf{Mikhail Belkin}: Resources (equal); Supervision (equal); Writing – review \& editing (equal). \textbf{David Burghoff}: Conceptualization (lead); Project administration (lead); Funding acquisition (lead); Supervision (equal); Writing – review \& editing (equal).

\section*{Data Availability}
The data that support the findings of this study are available from the corresponding author upon reasonable request.

\bibliography{aipsamp}

\end{document}